\documentclass[
    reprint,
    amsmath,
    amssymb,
    aps
]{revtex4-2}

\usepackage[T1]{fontenc}
\usepackage{amsmath,amssymb,amsthm,mathtools}

\DeclareMathOperator{\Tr}{Tr}
\newcommand{\norm}[1]{\lVert #1\rVert}
\usepackage{graphicx}
\usepackage{dcolumn}
\usepackage{bm}
\usepackage{physics}
\usepackage{amsmath,amssymb,amsthm,mathtools,bm}
\usepackage{tikz}
\usetikzlibrary{quantikz}
\usepackage{comment}

\newtheorem{thm}{Theorem}[section]

\newtheorem{lem}[thm]{Lemma}

\newtheorem{assum}[thm]{Assumption}

\newtheorem{prob}[thm]{Problem}

\newtheorem{test}[thm]{Test}

\begin{document}

\title{Interpretability in Quantum Machine Learning}



\author{Michael Montgomery}
\email{mmontgomery@cascadequantum.com}
\affiliation{
Cascade Quantum, Inc.
}

\author{Sonika Johri}
\affiliation{
Cascade Quantum, Inc.
}



\date{\today}

\begin{abstract}
Despite the success of machine learning methods in building powerful predictive models, their interpretability can be significantly limited. In this work, we construct circuits for Fourier sampling of approximate quantum classifiers that work on data where both the input and the output are encoded as binary strings. Under a gauge invariance assumption on the distribution of trained unitaries, we show that the bias and variance of Fourier sampling probabilities across independent training runs are governed by the Hilbert space dimension of the feature register and the indecisiveness of the classifier. We then devise an efficient numerical test to check for consistency with the gauge invariance assumption and apply it to several models trained with the Red Cedar quantum machine learning framework on gene expression data using up to 14 qubits. The models satisfy the test conditions, highlighting that Red Cedar–trained quantum classifiers can provide efficient interpretability alongside prediction, thereby expanding the potential uses of quantum computers in data-driven discovery.
\end{abstract}


\maketitle


\section{Introduction}
Machine learning methods have become increasingly capable at training predictive models in complex application domains. However, many of these models are effectively black-boxes that offer limited insight into how their inputs contribute to their predictions. This lack of interpretability can have significant consequences \cite{Rud19}, particularly in high-stakes domains such as medicine and finance, where understanding the basis of a prediction is often as important as its accuracy. Consequently, regulatory frameworks in these domains increasingly require
models to satisfy clear interpretability requirements.

Interpretations of a predictive model are typically algorithmic approximations, that have some or all of the following features; consistent predictions with the model, a more space efficient representation, a more time efficient implementation, or an external meaning that can be tested or validated. A predictive model may have many distinct interpretations of varying quality. Some methods to generate interpretations of predictive models resemble compression. Various notions of interpretability are  explored for quantum machine learning models in \cite{GB26}.

One such approach is to represent predictive models in the Fourier domain, a technique extensively studied in both classical and quantum machine learning (see \cite{Mor25}, \cite{GAK26}, \cite{WPSGNB26}, and \cite{WPS25}). 
The appeal of a Fourier representation for interpretability lies in its potential to capture the essential structure of a predictive model using a small number of dominant modes. In the context of quantum machine learning, Schuld et al. \cite{SSM21} demonstrated that predictions obtained from parametrized quantum circuits can be expressed as Fourier-type sums in the input variables, with the accessible frequencies determined by the data encoding strategy. In particular, for functions defined over binary input variables, the natural Fourier representation is given by the Walsh–Hadamard expansion, in which each Fourier mode corresponds to a subset of the input variables. The associated Fourier coefficients can thus characterize both individual feature contributions and higher-order feature interactions. 

`The computational challenge, however, lies in efficiently identifying these modes. Classical algorithms such as Goldreich–Levin and SPRIGHT can identify dominant Fourier modes of Boolean functions, although their efficient recovery may depend on properties of the Fourier spectrum and requires the ability to evaluate the function beyond the provided dataset (see \cite{LBPR14} and \cite{Gol98}). The authors of \cite{ANOBHKLR21} addressed this challenge using classical machine learning and regularization techniques to construct predictive models amenable to the extraction of Walsh–Hadamard coefficients using SPRIGHT.

In this article, we study quantum Fourier sampling as a means of 
interpreting learned quantum circuits, represented by unitaries 
$U_* \in B(\mathbb C^2 \otimes \mathbb C^{2^n})$. The training of such quantum circuits from classical data has been proposed in \cite{joh25}.
Measuring the first qubit of the quantum state 
$U_*\ketbra{0,b}U_*^\dagger$ once for each input 
$b \in \{0,1\}^n$ yields a realization of a Boolean function 
$f \colon \{0,1\}^n \to \{0,1\}$. In this sense, the circuit 
$U_*$ encodes a probability distribution $F_*$ over Boolean 
functions. However, distinct unitaries encoding the same distribution 
$F_*$ may exhibit different quantum Fourier sampling behavior 
due to quantum coherences that are not determined by the 
classical prediction probabilities used to train the circuit. For quantum Fourier sampling to provide a 
meaningful interpretation of the learned predictive model, it is 
therefore desirable that its outcomes depend primarily on $F_*$, 
rather than on the particular unitary that encodes it.

We investigate the conditions under which this approximate 
independence from the choice of unitary holds, and whether it 
leads to consistent Fourier sampling behavior across training 
runs that produce different unitaries encoding the same 
distribution $F_*$. We show that both properties hold provided 
that $F_*$ has sufficiently small pointwise variance and that 
the distribution over learned unitaries satisfies a certain 
gauge invariance assumption (see Assumption 
\ref{Red_Cedar_assum2}). Furthermore, we show that the expected 
quantum Fourier sampling distribution approximates the sampling 
distribution associated with the finite Fourier transform of 
the mean function of $F_*$, up to an error proportional to 
$2^{-n}$. Related calculations of the expected quantum Fourier 
sampling distribution appear in \cite{CHINS24}; however, to the 
best of our knowledge, the present setting and the corresponding 
variance analysis are novel.

Finally, we test our assumptions on the quantum machine learning platform, Red Cedar, introduced in \cite{joh25}. Models are trained to identify one of 4 subtypes of colorectal cancer from the binarized expression levels of 61 genes. Bit-bit encoding is used which assigns separate qubit registers for the input features and the output class, in line with the definition of $U_*$. The empirical results in section \ref{empirical results} are consistent with trained unitaries $U_*$ being typical samples from a distribution $\nu$ satisfying assumption \ref{Red_Cedar_assum2} or \ref{weak_Red_Cedar_assum2}, and $U_*$ encoding an $F_*$ that is sufficiently decisive to be Fourier sampled.

The empirical tests performed here consist of models with 6 to 12 feature qubits and 2 class qubits trained on a classical simulator. The training dataset contains 519 samples and the testing dataset consisted of 409 samples. For the smaller models, after accounting for collisions, the training dataset saturates the entire space of potential feature inputs. For the 14 qubit model, the training dataset could cover at most $12.6\%$ of all possible feature inputs. There are still many open questions about generalization for larger models and how that impacts quantum Fourier sampling.

For instance, when the training samples compose an exponentially small portion of all possible feature inputs can quantum machine learning methods reliably generalize logical rules consistent with the training data? Related to this question, the success of quantum Fourier sampling depends on the variance of $F_*$ being sufficiently small. When the training data covers an exponentially small portion of the input space, are these models inherently decisive off the training data or are new methods required to incentivize decisiveness in training? We do not attempt to answer these questions in this article, but plan to explore them in future work.

Whether classical adversaries to quantum Fourier sampling exist is another important question. Since our main goal is validating the ability to Fourier sample trained unitaries, we do not explore this here. \textit{Neural Fourier Surrogates}, developed in \cite{KMKCYR26} may provide classical adversaries for quantum Fourier sampling. However, to develop a neural Fourier surrogate that samples a finite Fourier transform instead of Fourier series coefficients will require more work. We leave a proper comparison against such classical approaches for future work.

In \cite{BBGPS26}, the authors argue that spectral methods, particularly those that operate on the Fourier domain of a machine learning model are naturally implemented in quantum machine learning. This can be seen structurally in some quantum machine learning approaches which use the quantum Fourier transform in the architecture of the model. While, in this work, the models trained in Red Cedar do not explicitly incorporate the quantum Fourier transform into its architecture, during the learning process a model may move into a Fourier basis. If models naturally shift into the Fourier basis then quantum Fourier sampling may be able to approximately extract the Fourier basis representation of the model.

Finally, there are several good reasons to conjecture that quantum Fourier sampling outperforms classical methods for realistic problems. In appendix \ref{complexity_theory} we provide an overview of known results in complexity theory relevant to Fourier sampling. 

\section{Expected behavior of quantum Fourier sampling}\label{theory}
The Quantum Fourier sampling algorithm and the related quantum Goldreich Levin algorithm share a common strategy; take a quantum oracle $U_*$ encoding a classical function, $C(z)$
\begin{equation}
U_*\ket{0}\ket{z}=\ket{C(z)}\ket{z}
\end{equation}
and sample a circuit of the form
$$C = \begin{quantikz}[column sep=0.2cm]
\lstick{$\ket{0}$} & \qw & \gate[2]{U_*} & \gate{Z} & \gate[2]{U_*^{-1}} & \qw & \qw & \qw & \qw\\
\lstick{$\ket{0^n}$} & \gate{H^{\otimes n}}& \qw           & \qw      & \qw               & \qw & \gate{H^{\otimes n}} & \qw & |[meter]|
\end{quantikz}$$
to extract the magnitude of Fourier coefficients of $f(z) = (-1)^{C(z)}$ (see \cite{AR02}, \cite{BV97}, and \cite{FU15}). In this ideal situation, measuring the final state in the computational basis yields an outcome \(\ket{0,s}\) with probability
\[
\Pr[s] = |a_s|^2.
\]
where
\[
f(z) = \sum_{s\in\{0,1\}^n} a_s (-1)^{s\cdot z}.
\]
For an outline of the computation see appendix \ref{ideal_sampling}.

In practice we will not have access to quantum circuits perfectly implementing an oracle as above. The unitaries produced with quantum machine learning generate superpositions of classes for each sample. The presence of this superposition generates many cross terms in the quantum Fourier sampling circuit that depend on the specific unitary being used and not just the target classification. In this section we build conditions sufficient to prove that quantum Fourier sampling gives consistent meaningful results for a typical learned oracle $U_*$.

We also generalize beyond binary features and classification. The circuit above is just a special case of the circuit we will analyze. A similar analysis has been carried out for the special case above in \cite{AR02}.

\subsection{Notation}
We generalize to a quantum circuit acting on the tensor product of three Hilbert spaces, $H_A=l^2(A,\lambda_A)$, $H_B = l^2(B,\lambda_B)$, and $K$ where $A$ and $B$ are finite abelian groups, $\lambda$ is the Haar measure, and $K$ is an auxiliary register. Let $0$ denote the identity elements of $A$ and $B$, and $\ket{0}$ their corresponding vectors in $H_A$ and $H_B$. We also let $\ket{0}$ denote a fixed vector of $K$. Using the quantum Fourier transform for $B$ we can unitarily transform from $H_B$ to $H_{\hat{B}} = l^2(\hat{B},\widehat{\lambda_B})$, the Hilbert space with orthonormal basis given by the Pontryagin dual of $B$. Any unitary $U_*\in B(H_A \otimes H_B \otimes K)$ acting on $\ket{0}\ket{b}\ket{0}$ has the form
\begin{equation}\label{unitary}
U_*\ket{0}\ket{b}\ket{0} = \sum_{a \in A} \alpha_{a,b} \ket{a}\ket{\varphi_{a,b}}
\end{equation}
where $\alpha_{a,b} \in \mathbb C$ and $\ket{\varphi_{a,b}} \in H_B \otimes K$ are unit vectors. From this unitary we define a distribution, $\mu$, on the space of function $f \colon B \to A$ defined by
$$\text{Pr}_\mu(f) = \prod_{b \in B} |\alpha_{f(b),b}|^2.$$
Let $F$ denote the random variable defined by $\mu$, i.e. $\text{Pr}(F(b)=a) = |\alpha_{a,b}|^2$. 

Instead of the $Z$-gate in the circuit above, we consider a map from $A$ into the unit modulus complex numbers denoted by the function $\chi \colon A \to S^1 \subset\mathbb C$, and the associated quantum gate $U_\chi \ket{a} = \chi(a)\ket{a}$. Finally, the unitary $\mathcal F : H_{B} \to H_{\hat{B}}$ denotes the finite Fourier transform on $B$,
$$\mathcal F \ket{b} = \frac{1}{\sqrt{|B|}} \sum_{\beta \in \hat{B}} \beta(b) \ket{\beta}$$

In this section we analyze the statistical behavior of the following quantum Fourier sampling circuit.
$$C = \begin{quantikz}[column sep=0.2cm]
\lstick{$\ket{0}$} & \qw & \gate[3]{U_*} & \gate{U_\chi} & \gate[3]{U_*^{-1}} & \qw & \qw & \qw & |[meter]| & & H_A\\
\lstick{$\ket{0}$} & \gate{{\mathcal F}^{-1}}& \qw           & \qw      & \qw               & \qw & \gate{\mathcal F} & \qw & |[meter]| & & H_B \\
\lstick{$\ket{0}$} & \qw & \qw & \qw & \qw & \qw & \qw & \qw & \qw & & K\\
\end{quantikz}$$
In particular, we show that quantum Fourier sampling reliably extracts the modulus of  Fourier modes of the expected function $\mathbb E_\mu[\chi(F)]$ up to an exponentially small error. For this result to hold we must make two technical assumptions. We carefully set up these technical assumptions now.

In the context of learned unitaries, we assume that the loss function, $L$, only depends on $F$ and $F_*$ and for any sufficiently small $\varepsilon >0$ there is a constant $l_\varepsilon$ such that $L(F,F_*) < l_\varepsilon$ implies that
$$\lVert F - F_*\rVert_{\ell_1} =  \sum_{\substack{a \in A\\ b \in B}} \frac{\left\lvert\text{Pr}(F(b)=a) - \text{Pr}(F_*(b)=a)\right\rvert}{|A||B|} \leq \varepsilon.$$
In appendix \ref{quantum_machine_learning} we show how a typical loss function applied to binned data is well modeled by this assumption.
For the remainder of this section we say our model has a \textit{successful training run} if $U_*$ induces the probability distribution $F_*$.

We are concerned with distributions of unitaries $U_*$ that generate the target random variable $F_*$. Taking $P_a = \ketbra{a} \otimes \text{Id}$ and $Q_b = \ketbra{0,b,0}$, this set of unitaries is given by
$$\mathcal U_{F_*} = \left\{U  \mid \text{Tr}(P_aUQ_bU^\dagger) = \text{Pr}(F_*(b)=a)\right\}.$$
Observe that this set preserved by left multiplication by unitary gates controlled by the $H_A$ register, $\mathcal U_A =\{v|[v,P_a]=0, a \in A\}$. It is also preserved by right multiplication by
$$\mathcal U_B = \{\text{Id} \otimes D_\theta \otimes \text{Id} \colon D_\theta\ket{b} = e^{i\theta_b} \ket{b} \text{ for }b\in B\}.$$
These groups may be considered gauge groups of the circuit with respect to the loss function. Since different successful Red Cedar training runs implement different unitaries from $\mathcal U_{F_*}$ due to different random choices made, training runs are sampling an unknown distribution, $\nu$ on $\mathcal U_{F_*}$.

\subsection{Quantum Fourier sampling with learned oracles}

The success of Fourier sampling with $U_*$ relies on $F_*(b)$ having a low variance for all $b \in B$. In the ideal case this variance is low and the first register always measures as $\ket{0}$. The main theorem \ref{Fourier_Sampling_Theorem} filters out samples where the $A$ register does not result in a measurement of $\ket{0}$. We call the $A$ register at the end of the quantum Fourier sampling circuit the \textit{indicator qubits} since a low probability of measuring $\ket{0}$ in that register is a failure mode of quantum Fourier sampling with $U_*$. Measurements with zeros for all indicator qubits are called \textit{successful Fourier samples}. We will see that the probability of successful Fourier sampling is related to the \textit{indecisiveness} of $\chi(F_*)$ which is defined by
$$D = \frac{1}{\lvert B \rvert}\sum_{b \in B} \left(1 - \left\lvert\mathbb E_\mu[\chi(F_*)](b)\right\rvert^2\right).$$
Note that $D$ is between zero and one where a large value of $D$ means the model is highly indecisive. We will need one more assumption on the statistics of model training. This assumption controls the cross terms that appear in the quantum Fourier sampling circuit due to an imperfect oracle $U_*$. Specifically we need the complex random variables
$$M_{b',b}(U_*) :=\bra{0,b',0} U_*^\dagger(U_\chi \otimes id \otimes id)U_* \ket{0,b,0}$$
to have a zero expected value and mutually zero covariance. We capture this condition by assuming the distribution of unitaries that our learning procedure samples from is invariant under a right group action by $\mathcal U_B$. This is well motivated since the loss function is blind to the $\mathcal U_B$ unitary group action. We will test the assumption in the next section.

\begin{assum}[Diagonal Haar gauge invariance]\label{Red_Cedar_assum2}
The distribution, $\nu$, on $\mathcal U_{F_*}$ is invariant under the right action of $$\mathcal U_B =\{\text{Id} \otimes D_\theta \otimes \text{Id} \colon D_\theta \ket{b} = e^{i\theta_b} \ket{b} \text{ for }b\in B\}.$$
\end{assum}

Although sampling Haar random diagonal unitaries generally requires exponential resources, their low-order moments can be efficiently approximated using random Hamiltonian evolutions establish that such evolutions constitute approximate diagonal unitary $t$-designs (see theorem 16 from \cite{BHHP25}). Consequently, measurement statistics governed by the corresponding moments can be reproduced to controllable accuracy using polynomial-size quantum circuits. Since quantum Fourier sampling includes two instances of $D_\theta$ and $D_\theta^\dagger$, approximate unitary $2$-designs suffice to make the expected value statistics practically indistinguishable from Haar random unitaries. Since unitary $2$-designs do not form a subgroup we must also use an approximate form of invariance under multiplication. We can formulate this as a weaker assumption.
\begin{assum}[Weak gauge invariance]\label{weak_Red_Cedar_assum2}
Fix an $\varepsilon >0$ and $\delta >0$. Then $\nu$ is approximately invariant under multiplication by $\varepsilon$-approximate diagonal unitary $2$-designs up to an error $\delta$ in total variation.
\end{assum}

The circuit design and training for Red Cedar may naturally induce an approximate sampling invariance under diagonal unitary $2$-designs. In section \ref{empirical results} we test conditions consistent with this hypothesis. Assumptions \ref{Red_Cedar_assum2} and \ref{weak_Red_Cedar_assum2} also highlight a practical intervention to improve quantum Fourier sampling with trained unitaries. For the theoretical results below we will assume a Haar random distribution for simplicity.

\begin{lem}\label{covariance_lemma}
Under assumption \ref{Red_Cedar_assum2}, the random variable $M_{b,b'}$ has expected values $\mathbb E_\nu[M_{b,b'}]=0$ for $b \neq b'$ and zero covariance $\mathbb E_\nu[M_{x,y} \overline{M_{z,w}}] = 0$ for $(x,y) \neq (z,w)$ and $x \neq y$.
\end{lem}

\begin{proof}
Let $D \in B(H_B)$ be the diagonal operator $D\ket{b} = e^{i\theta_b} \ket{b}$. Since $\nu$ is invariant under right multiplication by $(\text{Id} \otimes D \otimes \text{Id})$ and
$$M_{b,b'}(U_*(\text{Id} \otimes D \otimes \text{Id})) = e^{i(\theta_b -\theta_{b'})} M_{b,b'}(U_*),$$
then averaging over operators $D \in \mathcal U_B$ yields $\mathbb E_\nu[M_{b,b'}]=0$ as $\int_{[0,2\pi]} e^{i(\theta_b - \theta_{b'})} d\theta_b = 0$ for $b \neq b'$. The same argument applies to $\mathbb E_\nu[M_{x,y} \overline{M_{z,w}}]$ when $(x,y) \neq (z,w)$ and $x \neq y$.
\end{proof}
We need one more technical lemma to estimate a fourth moment in the main theorem. This lemma is a complex version of the theorem 6.1.1 in \cite{Ver18} with a similar proof.
\begin{lem}[see theorem 6.1.1 from \cite{Ver18}]\label{fourth_moment_lemma}
Let $z_1,\ldots,z_d$ be independent random variables, uniformly distributed
on the unit circle.  Let
$C\in M_d(\mathbb C)$ satisfy $C_{jj}=0$ for every $j$.  Then
$$\mathbb E [|z^*Cz|^4]
  \leq 64\,\norm{C}_F^4
  =64\left(\sum_{j\neq k}|C_{jk}|^2\right)^2,$$
where $z=(z_1,\ldots,z_d)^\mathsf{T}$ and $\norm{C}_F$ denotes the Frobenius norm.
\end{lem}
\begin{proof}
Write
$$Y=z^*Cz=\sum_{j\ne k}C_{jk}\overline{z_j}z_k.$$
Independently of $z$, choose a random subset $S\subseteq[d]:=\{1,\ldots,d\}$
by placing each index in $S$ with probability $1/2$, independently, and let
$T=[d]\setminus S$.  Define the cross-partition sum
$$Y_S=\sum_{\substack{j\in S\\k\in T}}C_{jk}\overline{z_j}z_k.$$
For every ordered pair $j\ne k$, the probability that $j\in S$ and $k\in T$
is $1/4$.  Hence, pointwise in $z$,
\begin{equation}\label{eq:recover}
  Y=4\,\mathbb E_S[Y_S].
\end{equation}
By Minkowski's inequality in $L^4(\mathbb T^d)$,
\begin{equation}\label{eq:minkowski}
  \norm{Y}_{L^4(z)}\le 4\,\mathbb E_S\bigl[\norm{Y_S}_{L^4(z)}\bigr].
\end{equation}

Fix $S$ and $T$ and set
$$v_j=\sum_{k\in T}C_{jk}z_k\quad(j\in S),
  \qquad Y_S=\sum_{j\in S}\overline{z_j}v_j.$$
Conditioned on $(z_k)_{k\in T}$, the numbers $v_j$ are fixed and the phases
$(z_j)_{j\in S}$ are independent and uniform.  Their fourth-moment identity gives
\begin{align}
  \mathbb E_{z_S}\bigl[|Y_S|^4\mid z_T\bigr]
  &=2\left(\sum_{j\in S}|v_j|^2\right)^2
    -\sum_{j\in S}|v_j|^4 \notag\\
  &\le 2\left(\sum_{j\in S}|v_j|^2\right)^2.
  \label{eq:linear-fourth}
\end{align}
Consider the submatrix, $C_{S,T}$, with row indices in $S$ and column indices
in $T$ and define $H= C_{S,T}^*C_{S,T}$.  Then
\[
  \sum_{j\in S}|v_j|^2=\norm{C_{S,T} z_T}_2^2=z_T^*Hz_T.
\]
Expanding the square and using independence of the uniform phases yields
\begin{align*}
  \mathbb E_{z_T}\bigl[(z_T^*Hz_T)^2\bigr]
  &=(\Tr H)^2+\sum_{k\ne\ell}|H_{k\ell}|^2\\
  &\le(\Tr H)^2+\Tr(H^2)
   \le 2(\Tr H)^2.
\end{align*}
The last inequality follows from positive semidefiniteness of $H$.  Combining this with
\eqref{eq:linear-fourth} and $\Tr (H)=\norm{C_{S,T}}_F^2$ gives
$$\mathbb E_z|Y_S|^4\le4\norm{C_{S,T}}_F^4,$$
and so $$\norm{Y_S}_{L^4(z)}\le\sqrt2\,\norm{C_{S,T}}_F.$$
Substituting into \eqref{eq:minkowski} and applying Cauchy--Schwarz in the
random subset $S$,
\begin{align*}
  \norm{Y}_{L^4(z)}
  &\le4\sqrt2\,\mathbb E_S\bigl[\norm{C_{S,T}}_F\bigr]\\
  &\le4\sqrt2\left(\mathbb E_S\norm{C_{S,T}}_F^2\right)^{1/2}.
\end{align*}
Finally, because $C$ has zero diagonal and every ordered pair of distinct
indices crosses the random partition in the specified direction with
probability $1/4$,
\[
  \mathbb E_S\norm{C_{S,T}}_F^2
  =\sum_{j\ne k}|C_{jk}|^2\Pr(j\in S,\,k\in T)
  =\frac14\norm{C}_F^2.
\]
Thus $\norm{Y}_{L^4(z)}\le2\sqrt2\,\norm{C}_F$.  Taking fourth powers
proves the lemma.
\end{proof}

The following theorem ties together the expected measurements of the quantum Fourier sampling algorithm and the Fourier modes of the expected function $\mathbb E_\mu[\chi(F_*)]$. We will make use of the non-unitary Fourier transform of functions $g \colon B \to \mathbb C$ given by
$$\hat{g}(\beta) = \frac{1}{|B|} \sum_{b \in B} g(b)\hat{\beta}(b).$$

\begin{thm}\label{Fourier_Sampling_Theorem}
Under assumptions \ref{Red_Cedar_assum2} we have
$$0\leq \mathbb E_\nu[\text{Pr}(\beta|U_*)] -  \left| \widehat{\mathbb E_\mu[\chi(F_*)]}(\beta)\right|^2 = \varepsilon(\chi(F_*),\nu) \leq \frac{D}{|B|}$$
where $\mathbb E_\nu[\text{Pr}(\beta|U_*)]$ is the expected probability of measuring $\ket{0,\beta,0}$ among all successful training runs, $\varepsilon$ is a positive number depending only on $F_*$ and $\nu$, and $D \leq 1$ is the indecisiveness defined earlier. Furthermore, the variance of $\text{Pr}(\beta|U_*)$ has a similar bound
$$\mathbb V_\nu[\text{Pr}(\beta|U_*)] \leq \frac{8D \left\lvert \widehat{\mathbb E_\mu[\chi(F_*)]}(\beta)\right\rvert^2}{|B|} + \frac{128D^2}{|B|^2}.$$

\end{thm}

\begin{proof}
Define
$$M_{b',b} :=\bra{0,b',0} U_*^\dagger(U_\chi \otimes id \otimes id)U_* \ket{0,b,0}$$
$$ = \sum_{a \in A} \overline{\alpha_{a,b'}} \alpha_{a,b} \chi(a) \braket{\varphi_{a,b'}}{\varphi_{a,b}}$$
and observe that $M_{b,b} = \sum_{a \in A} |\alpha_{a,b}|^2 \chi(a)= \mathbb E_\mu[\chi(F_*)](b)$.
Now when we add the quantum Fourier transforms and measure $\bra{0,\beta,0}$,
$$\bra{0,\beta,0} \mathcal F U_*^\dagger(U_\chi \otimes id \otimes id)U_* \mathcal F^{-1} \ket{0, 0, 0}$$
$$=\frac{1}{|B|} \sum_{b,b' \in B} M_{b,b'} \beta(b)$$
$$ = \frac{1}{|B|} \sum_{b \in B} \mathbb E_\mu[\chi(F_*)](b) \beta(b) + \frac{1}{|B|} \sum_{b \neq b' } M_{b,b'} \beta(b)$$
$$ = \widehat{\mathbb E_\mu[\chi(F_*)]}(\beta) + \frac{1}{|B|} \sum_{b \neq b' } M_{b,b'} \beta(b)$$
This gives the probability, $\text{Pr}(\beta|U_*)$, of measuring $\ket{0,\beta,0}$
$$\text{Pr}(\beta|U_*) = \left| \widehat{\mathbb E_\mu[\chi(F_*)]}(\beta)\right|^2$$
$$+\frac{1}{|B|^2} \sum_{x \neq y, z\neq w} M_{x,y} \overline{M_{z,w}} \beta(x) \overline{\beta(z)}$$
$$+ 2Re\left( \frac{1}{|B|} \sum_{\substack{b,b' \in B \\ b \neq b'}}\overline{M_{b,b'}} \overline{\beta(b)} \widehat{\mathbb E_\mu[\chi(F_*)]}(\beta) \right).$$
By assumption \ref{Red_Cedar_assum2}
$$\mathbb E_\nu\left[M_{x,y} \overline{M_{z,w}}\right] =0 \text{ for }(x,y) \neq (z,w) \text{ and } x \neq y,$$
$$\mathbb E_\nu\left[ M_{x,y}\right] = 0 \text{ for } x \neq y,$$
and so
$$ \mathbb E_\nu[\text{Pr}(\beta|U_*)] -  \left| \widehat{\mathbb E_\mu[\chi(F_*)]}(\beta)\right|^2 = \frac{1}{|B|^2} \sum_{\substack{b,b' \in B \\ b \neq b'}} \mathbb E_\nu[\lvert M_{b,b'} \rvert^2]$$
By unitarity, the matrix
$$\left(M_{b,b'}\right)_{b,b' \in B} = P_B U_*^\dagger(U_\chi \otimes id \otimes id)U_* P_B$$
where $P_B=\ketbra{0} \otimes id_B \otimes \ketbra{0}$, has operator norm less than one. Hence, $\sum_{b' \in B} |M_{b,b'}|^2 \leq 1$ for any fixed $b \in B$ and so
$$\sum_{\substack{b,b' \in B \\ b \neq b'}} |M_{b,b'}|^2 \leq \sum_{b \in B} 1- |\mathbb E_\mu[\chi(F_*)](b)|^2.$$
Therefore
$$\mathbb E_\nu[\text{Pr}(\beta|U_*)] -  \left| \widehat{\mathbb E_\mu[\chi(F_*)]}(\beta)\right|^2$$
$$ = \frac{1}{|B|^2} \sum_{\substack{b,b' \in B \\ b \neq b'}} \mathbb E_\nu [\lvert M_{b,b'} \rvert^2] \leq \frac{D}{|B|}$$
where $D$ is the indecisiveness of $F_*$.

Now to compute the variance of $\text{Pr}(\beta|U_*)$ we need the expected value
$$\mathbb E_\nu[\text{Pr}(\beta|U_*)] = \left| \widehat{\mathbb E_\mu[\chi(F_*)]}(\beta)\right|^2 + \frac{1}{|B|^2}\sum_{\substack{b,b' \in B\\b \neq b'}} \mathbb E_\nu[|M_{b,b'}|^2].$$
To simplify notation, let
$$h(\beta) = \widehat{\mathbb E_\mu[\chi(F_*)]}(\beta), \quad \quad \eta(\beta) = \frac{1}{|B|} \sum_{\substack{b,b' \in B\\b \neq b'}} M_{b,b'} \beta(b),$$
and
$$\varepsilon = \frac{1}{|B|^2} \sum_{\substack{b,b'\in B\\b \neq b'}} \mathbb E_\nu[|M_{b,b'}|^2] = \mathbb E_\nu[|\eta(\beta)|^2] \leq \frac{D}{|B|}.$$
Note that only $\eta$ still has a dependency on the unitary $U_*$ and $\varepsilon$ only depends on $\chi(F_*)$ and $\nu$. Then
$$\text{Pr}(\beta|U_*) - \mathbb E_\nu [ \text{Pr}(\beta|U_*)]$$
$$=2Re(h(\beta)\overline{\eta(\beta)}) + (|\eta(\beta)|^2- \varepsilon)$$
which we will treat as the sum of two potentially correlated random variables. Another consequence of the Cauchy-Schwarz inequality gives $\mathbb V(X+Y) \leq 2(\mathbb V(X) + \mathbb V(Y))$ and so
$$\mathbb V_\nu[\text{Pr}(\beta|U_*)] \leq 2\mathbb V_\nu [ 2Re(h(\beta)\overline{\eta(\beta)})] + 2\mathbb V_\nu [(|\eta(\beta)|^2- \varepsilon)]$$
$$\leq 8 |h(\beta)|^2\varepsilon + 2\mathbb E_\nu[|\eta(\beta)|^4] - \varepsilon^2.$$
Therefore, it suffices to control the fourth moment of $|\eta(\beta)|$.

We may now apply assumption \ref{Red_Cedar_assum2} and lemma \ref{fourth_moment_lemma} on the matrix
$$C = \left( \frac{M_{b,b'}(U_*)\beta(b)}{|B|}  (1-\delta_{b=b'}) \right)_{b,b' \in B}.$$
As we saw in lemma \ref{covariance_lemma}
$$M_{b,b'}(U_*(\text{Id} \otimes D \otimes \text{Id})) = z_b\overline{z_{b'}} M_{b,b'}(U_*)$$
where $D\ket{b} = z_b \ket{b}$ and so lemma \ref{fourth_moment_lemma} becomes
$$\mathbb E_\nu\left[|\eta(\beta)|^4\right] = \mathbb E_{U \sim \nu} \mathbb E_z\left[ |z^* C z|^4\right]$$
$$\leq 64 \left( \sum_{\substack{b,b' \in B \\ b \neq b'}} \frac{|M_{b,b'}|^2}{|B|^2} \right)^2\leq \frac{64D^2}{|B|^2}.$$
Combining this fourth moment estimate with the variance from before gives the result
$$\mathbb V_\nu[\text{Pr}(\beta|U_*)] \leq \frac{8 |h(\beta)|^2D}{|B|} +\frac{128 D^2}{|B|^2}.$$
\end{proof}

One nice feature of theorem \ref{Fourier_Sampling_Theorem} is that the rank ordering of Fourier modes in the unnormalized distribution $\beta \sim \mathbb E_\nu[\text{Pr}(\beta|U_*)]$ is the same as the rank ordering of the true Fourier distribution $\beta \sim \left\lvert \widehat{\mathbb E_\mu[\chi(F_*)]}(\beta)\right\rvert^2$. While theorem \ref{Fourier_Sampling_Theorem} provides an interpretation of quantum Fourier sampling as the Fourier transform of $\mathbb E_\mu[\chi(F_*)]$, this misses the challenge of successfully applying quantum Fourier sampling. We only computed the probability of measuring the modes $\ket{0,\beta,0}$ which are not a complete computational basis. Any measurement that is not of this form cannot be interpreted by theorem \ref{Fourier_Sampling_Theorem}. Combining theorem \ref{Fourier_Sampling_Theorem} and Parseval's identity yields along with the fact that $\mathbb E_\nu[\text{Pr}(\beta|U_*)] \geq \left\lvert \widehat{\mathbb E_\mu[\chi(F_*)]}(\beta)\right\rvert^2$
$$\left\lvert \sum_{\beta \in \hat{B}} \mathbb E_\nu[\text{Pr}(\beta|U_*)] - (1-D) \right\rvert$$
$$=\left\lvert \sum_{\beta \in \hat{B}} \mathbb E_\nu[\text{Pr}(\beta|U_*)] - \frac{1}{|B|}\sum_{b \in B} \left\lvert \mathbb E_\mu[\chi(F_*)](b)\right\rvert^2 \right\rvert$$
$$= \sum_{\beta \in \hat{B}} \left\lvert \mathbb E_\nu[\text{Pr}(\beta|U_*)] - \left\lvert \widehat{\mathbb E_\mu[\chi(F_*)]}(\beta)\right\rvert^2 \right\rvert \leq D.$$
This shows a relationship between the probability of successfully measuring $\ket{0,\beta,0}$ for some $\beta$ and the indecisiveness of the random variables $F_*(b)$ for $b \in B$. Namely, for smaller values of the indecisiveness $D$, the probability of not measuring $\ket{0}$ in the indicator register becomes a proxy for $D$. Since the training loss captures the component of $D$ coming from the dataset, $1-\sum_{\beta \in \hat{B}} \text{Pr}(\beta|U_*)$ might be an efficiently measurable proxy for $D$ as the model's loss decreases. Experiments in the next section also analyze $\sum_{\beta \in \hat{B}} \text{Pr}(\beta|U_*)$ which we call the \textit{closure} of $U_*$.
 
\section{Numerical Results}\label{empirical results}

While assumption \ref{Red_Cedar_assum2} gives a nice result, performing sufficiently many training runs to approximate the distribution $\nu$ and directly compare against assumptions \ref{Red_Cedar_assum2} and \ref{weak_Red_Cedar_assum2} is computationally prohibitive. Instead we test the statistics of $M_{b,b'}$ uniformly with respect to $b,b' \in B$ for $5-10$ training runs on $8-14$ qubits each. The exact tests we run below verify that these quantities statistically decay in proportional to the dimension of the Hilbert space $H_B$ which is required in several calculations of the main theorem.

\begin{test}\label{test2}
For assumption \ref{Red_Cedar_assum2} implies the expected values of
$$M_{b,b'} =\bra{0,b',0}U_*^\dagger(Z \otimes \text{Id})U_*\ket{0,b,0}$$
and the covariance between these terms must be close to zero. If we fix a model $U_*$ and suppose that $M_{x,y}$, $M_{z,w}$ and $\beta(x)$ treated as random variables over uniformly chosen $(x,y) \neq (z,w)$, $x \neq y$ are statistically independent, then
$$\left|\text{Pr}(\beta|U_*) - \left|\widehat{\mathbb E_\mu[\chi(F_*)]}(\beta)\right|^2 \right| \leq \frac{D}{|B|} + 3\epsilon$$
if
$$\mathbb E[M_{b,b'}] \approx \frac{\epsilon}{|B|}$$ for $b \neq b'$. This claim easily follows from the calculation of $\text{Pr}(\beta|U_*)$ in the proof of theorem \ref{Fourier_Sampling_Theorem}.
\end{test}

\section{Application to a Gene Expression Dataset}

We demonstrate our approach on a gene expression dataset for the classification of colorectal cancer subtypes. The procedure consists of two stages: first, we train quantum classifiers to predict cancer subtypes from binarized gene expression levels; second, we incorporate the learned unitaries into the quantum Fourier sampling circuit described in Section II, using the Walsh–Hadamard transform to extract information about the Fourier spectra of the classifiers.

\subsection{Model Training}
\textit{Data Description and Preprocessing: }The training dataset consists of 61 features and 4 subtypes of colorectal cancer. Further, there are three datasets taken from separate studies that are pooled together to form a test dataset. Gene expression levels in each dataset are quantile normalized. The training dataset has 519 samples, while the constructed test dataset consist of 409 samples.

For each feature in the training dataset, we perform the following preprocessing: First the mean is removed and the data is rescaled to unit variance. Then a copula transform is applied to convert each feature to a uniform distribution. Next, each feature is min-max normalized between 0 and 1.

After this, each feature is discretized to 1 bit of precision so that the inputs can be encoded into a computational basis state of a qubit register directly. The discretization procedure collapses some samples to the same encoded bit string. Among such samples, there arise collisions which correspond to the same input corresponding to distinct outputs. In this case, the majority label is assigned to that input bit string while training.

Since 61 qubits would be required to load all the features which are beyond simulation capability, a Random Subspace Method is instead used. Here, random subsets of features are chosen to train multiple machine learning model, with the results  aggregated according to the desired learning task.

\textit{Model Architecture: }We use the bit-bit encoding scheme for training classifiers from \cite{joh25}, which assigns separate qubits to the encoded data and the output class. With 4 classes, $N_c=$ 2 bits are thus reserved for the output. We use a bipartite architecture for the variational quantum network with one layer of nodes connecting each qubit of the data qubit register to the output register. Each node consists of Pauli rotation gates $R_x$, $R_y$, $R_z$, and $R_{xx}$, $R_{yy}$, $R_{zz}$ to parametrize generic $2$-qubit gates between registers $A$ and $B$.  

\textit{Optimization Scheme:} An exact coordinate update scheme as described in \cite{joh25} is used to update the parameters of the quantum model. The parameters are updated in sequential order with 5 rounds of updates for each model. The batch for each update consists of all the samples in the discretized dataset. The loss function used is a linear combination of the probability of not finding the correct class, plus a penalty on the variance of the losses over the batch.

\textit{Software:} All model construction, training and analysis is carried out within the Red Cedar quantum machine learning framework. Quantum circuits are simulated on the Qiskit statevector simulator.

10 models each are trained for $N_q=$ 8, 10 and 12 qubits, and 5 models are trained for 14 qubits. Table \ref{tab:model_performance} show the results of the mean and aggregated accuracies on the combined test datasets as a function of the number of qubits. The aggregated accuracy is calculated by adding the probabilities of the prediction of a class from each trained model at a fixed qubit size and then assigning the class based on this accumulated probability. As seen in the Table, this procedure substantially increases the accuracy compared to the mean accuracy of each model by itself.

Within the fixed computational budget described above, we find that the models do not seem to improve between 12 to 14 qubits, therefore we pause training at that size. We note that since models are not trained to convergence, it is possible that longer training periods will lead to better accuracies. 

\begin{table*}[htbp]
    \centering
    \begin{tabular}{|c|c|c|c|}
        \hline
        \textbf{Qubits} & \textbf{Models} & \textbf{Test Accuracy Mean} &\textbf{Test Accuracy Aggregated} \\
        \hline
         8 & 10 & $0.611 \pm 0.0137$ & 0.775 \\
        10 & 10 & $0.633 \pm 0.0089$ & 0.802\\
        12 & 10 & $0.647 \pm 0.0122$ & 0.782\\
        14 &  5 & $0.649 \pm 0.0119$ & 0.800\\
        \hline
    \end{tabular}
    \caption{\textbf{Model Performance} The accuracy of the trained models on the test data for different numbers of qubits.}
    \label{tab:model_performance}
\end{table*}

\subsection{Fourier Sampling of Trained Models}

\begin{figure*}
    \centering
    \includegraphics[width=\linewidth]{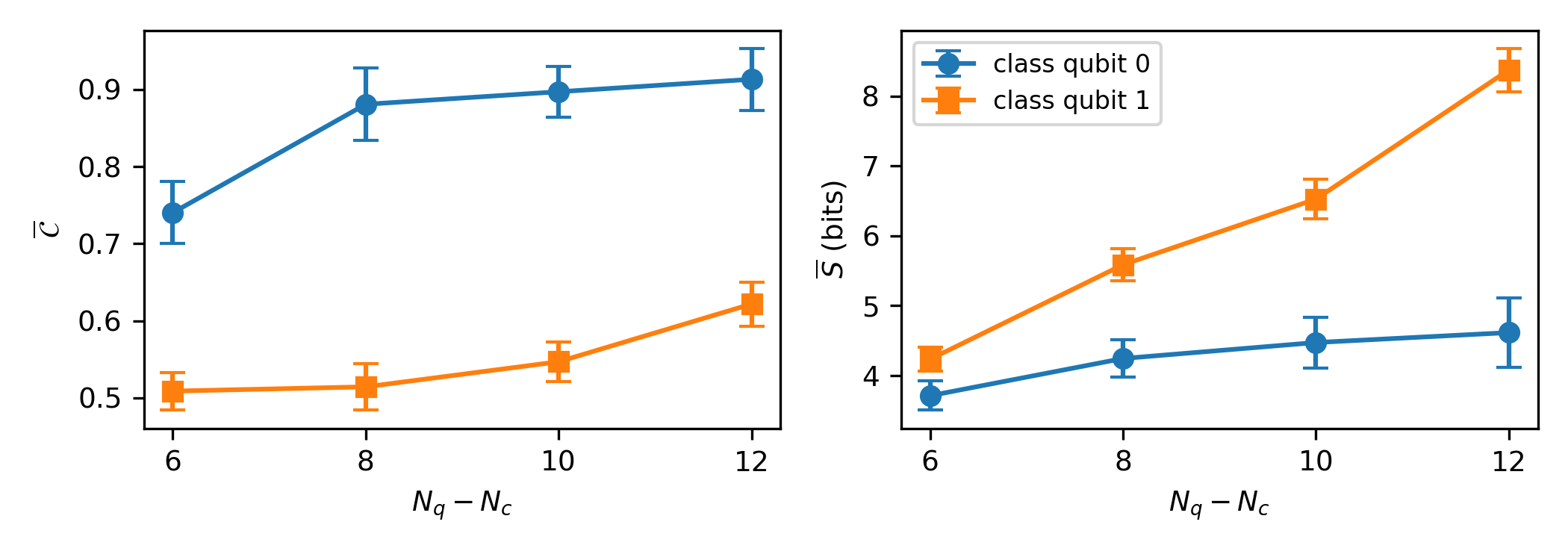}
    \caption{\textbf{Output of Fourier Sampling Circuit} The mean closure $\overline{\mathcal{C}}$ of the indicator qubits (left), and the entropy $\overline{\mathcal{S}}$ of the Fourier spectrum (right) from the feature qubits, as a function of the number of qubits in the model.}
    \label{figfinal_explainable_metrics_by_qubits}
\end{figure*}

The trained unitary models are then inserted into the first Fourier sampling circuit in Section II. The Z gate shown on the circuit acts on only one of the class qubits in a single Fourier sampling circuit. Since the models are not perfectly trained, the probability of measuring 0 on the indicator qubits is not 1. We call this probability the closure, $\mathcal{C}$. Figure \ref{figfinal_explainable_metrics_by_qubits} (left) shows how it changes as a function of the number of qubits for the models after the training procedure described above. We see that the mean closure $\mathcal{\bar{C}}$ increases with qubit count for both output qubits, however one qubit has significantly higher probability than the other.
Figure \ref{figfinal_explainable_metrics_by_qubits} (right) shows the mean entropy $\mathcal{\bar{S}}$ of the output distribution. We see that the qubit with higher probablity of convergence has an entropy that has stabilized while for the other one, it is still increasing. The entropy measures the compactness of the output distribution. In both cases, the entropy is below that of the number of data qubits. This compression in the Fourier spectrum  relates to the interpretability as fewer dominant modes imply that the model can be more efficiently represented than by the unitary acting on an exponentially large Hilbert space.

\begin{figure*}
    \centering
    \includegraphics[width=\linewidth]{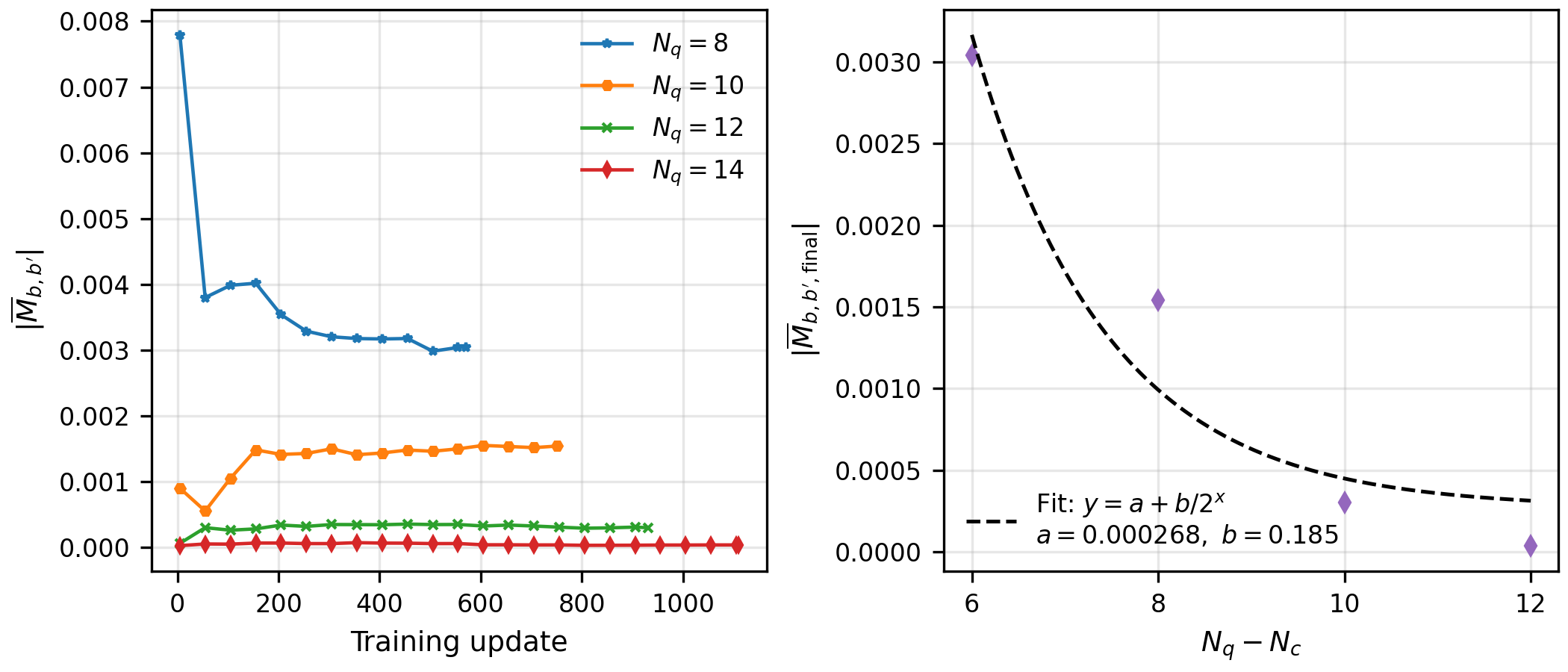}
    \caption{\textbf{Test III.I} \textit{(left)} Mean of the phases of the overlaps $M_{b,b'}$ as a function of the updates to the model parameters as the training progresses. \textit{(right)} A fit to an exponential decay with number of qubits for the mean overlap for the final trained models at each model size.}
    \label{fig:phase_flip_overlap_magnitude_by_qubits}
\end{figure*}

We then numerically perform Test III.1. At each qubit size, the numbers $M_{b,b'}$ are calculated for all $b\neq b'$, after which they are summed. The mean magnitude of this sum is then taken over all models at that size. The results are shown in Fig. \ref{fig:phase_flip_overlap_magnitude_by_qubits}. As can be seen, the value remains close to 0 throughout training. The final converged value also falls with the number of qubits. Comparing these results with the expected magnitudes, $\frac{\epsilon}{2^{N_q}}$, the expected values $\mathbb E[M_{b,b'}]$ decays as the reciprocal of $2^{N_q}$. This is in agreement with test \ref{test2}.

\section{Discussion}

Theorem \ref{Fourier_Sampling_Theorem} establishes conditions 
under which quantum Fourier sampling of learned oracles yields 
meaningful spectral information and consistent results across 
training runs. The gauge invariance assumption 
\ref{Red_Cedar_assum2} and the indecisiveness of the learned 
classifier are central to these guarantees. The numerical 
results obtained for models of up to 14 qubits motivate 
extending this approach to larger systems. The criteria 
developed in this work provide practical means of assessing 
whether Fourier sampling remains reliable as model size 
increases. Training larger models that are sufficiently 
decisive while avoiding barren plateaus remains an important 
challenge.

More importantly, quantum Fourier sampling is a promising class of problems that is likely classically hard to emulate at scale and offers an inherent interpretability for bit-bit encoded quantum machine learning models.

Applications of such interpretability will be covered in detail in upcoming work. In the context of 
gene expression data, for example, a predictive model can 
classify a patient sample, whereas its Fourier representation 
can reveal individual genes and higher-order gene interactions 
that are influential in the classification. Such information 
could help formulate hypotheses about the biological mechanisms 
underlying disease subtypes and guide the identification of 
potential therapeutic targets.

Finally, this work illustrates a broader approach to combining 
variational quantum machine learning with oracle-based quantum 
algorithms. Rather than constructing an oracle from an 
explicitly specified mathematical function, we learn an 
approximate oracle directly from empirical data. The bit-bit 
encoding approach of \cite{joh25} is particularly well suited 
to this purpose, as it allows a fixed learned unitary to act 
coherently on superpositions of distinct classical inputs. 
Our results establish conditions under which quantum Fourier 
sampling remains meaningful when an ideal deterministic oracle 
is replaced by a learned probabilistic classifier. Extending 
this approach to other oracle-based quantum algorithms is 
an interesting direction for future research.

\section{Acknowledgements}
The authors thank the Cascade Quantum team and Shunji Matsuura for fruitful discussion. Michael Edwards and Jonathan Rapisarda of BioInfo Solutions contributed the gene expression datasets which were further processed by Jackson Kubal.

\section{Software Availability}
Red Cedar is a quantum machine learning framework being developed by Cascade Quantum, Inc. The framework is accessible publicly via an API key which can be provided for research purposes upon request.


%
%
%
%


\bibliography{Bibliography}

\begin{thebibliography}{28}%
\makeatletter
\providecommand \@ifxundefined [1]{%
 \@ifx{#1\undefined}
}%
\providecommand \@ifnum [1]{%
 \ifnum #1\expandafter \@firstoftwo
 \else \expandafter \@secondoftwo
 \fi
}%
\providecommand \@ifx [1]{%
 \ifx #1\expandafter \@firstoftwo
 \else \expandafter \@secondoftwo
 \fi
}%
\providecommand \natexlab [1]{#1}%
\providecommand \enquote  [1]{``#1''}%
\providecommand \bibnamefont  [1]{#1}%
\providecommand \bibfnamefont [1]{#1}%
\providecommand \citenamefont [1]{#1}%
\providecommand \href@noop [0]{\@secondoftwo}%
\providecommand \href [0]{\begingroup \@sanitize@url \@href}%
\providecommand \@href[1]{\@@startlink{#1}\@@href}%
\providecommand \@@href[1]{\endgroup#1\@@endlink}%
\providecommand \@sanitize@url [0]{\catcode `\\12\catcode `\$12\catcode `\&12\catcode `\#12\catcode `\^12\catcode `\_12\catcode `\%12\relax}%
\providecommand \@@startlink[1]{}%
\providecommand \@@endlink[0]{}%
\providecommand \url  [0]{\begingroup\@sanitize@url \@url }%
\providecommand \@url [1]{\endgroup\@href {#1}{\urlprefix }}%
\providecommand \urlprefix  [0]{URL }%
\providecommand \Eprint [0]{\href }%
\providecommand \doibase [0]{https://doi.org/}%
\providecommand \selectlanguage [0]{\@gobble}%
\providecommand \bibinfo  [0]{\@secondoftwo}%
\providecommand \bibfield  [0]{\@secondoftwo}%
\providecommand \translation [1]{[#1]}%
\providecommand \BibitemOpen [0]{}%
\providecommand \bibitemStop [0]{}%
\providecommand \bibitemNoStop [0]{.\EOS\space}%
\providecommand \EOS [0]{\spacefactor3000\relax}%
\providecommand \BibitemShut  [1]{\csname bibitem#1\endcsname}%
\let\auto@bib@innerbib\@empty
\bibitem [{\citenamefont {Rudin}(2019)}]{Rud19}%
  \BibitemOpen
  \bibfield  {author} {\bibinfo {author} {\bibfnamefont {C.}~\bibnamefont {Rudin}},\ }\bibfield  {title} {\bibinfo {title} {Stop explaining black box machine learning models for high stakes decisions and use interpretable models instead},\ }\href@noop {} {\bibfield  {journal} {\bibinfo  {journal} {Nat. Mach. Intell.}\ ,\ \bibinfo {pages} {206}} (\bibinfo {year} {2019})}\BibitemShut {NoStop}%
\bibitem [{\citenamefont {Gili}\ and\ \citenamefont {Bradshaw}(2026)}]{GB26}%
  \BibitemOpen
  \bibfield  {author} {\bibinfo {author} {\bibfnamefont {K.}~\bibnamefont {Gili}}\ and\ \bibinfo {author} {\bibfnamefont {Z.~P.}\ \bibnamefont {Bradshaw}},\ }\href {https://arxiv.org/abs/2607.13827} {\bibinfo {title} {Inherent interpretability provides inherent value in quantum machine learning}} (\bibinfo {year} {2026}),\ \Eprint {https://arxiv.org/abs/2607.13827} {arXiv:2607.13827 [quant-ph]} \BibitemShut {NoStop}%
\bibitem [{\citenamefont {Morales}(2025)}]{Mor25}%
  \BibitemOpen
  \bibfield  {author} {\bibinfo {author} {\bibfnamefont {R.}~\bibnamefont {Morales}},\ }\href {https://arxiv.org/abs/2511.00185} {\bibinfo {title} {Shap values through general fourier representations: Theory and applications}} (\bibinfo {year} {2025}),\ \Eprint {https://arxiv.org/abs/2511.00185} {arXiv:2511.00185 [math.OC]} \BibitemShut {NoStop}%
\bibitem [{\citenamefont {Gorji}\ \emph {et~al.}(2026)\citenamefont {Gorji}, \citenamefont {Amrollahi},\ and\ \citenamefont {Krause}}]{GAK26}%
  \BibitemOpen
  \bibfield  {author} {\bibinfo {author} {\bibfnamefont {A.}~\bibnamefont {Gorji}}, \bibinfo {author} {\bibfnamefont {A.}~\bibnamefont {Amrollahi}},\ and\ \bibinfo {author} {\bibfnamefont {A.}~\bibnamefont {Krause}},\ }\bibfield  {title} {\bibinfo {title} {Shap values via sparse fourier representation},\ }in\ \href {https://doi.org/10.52202/085713-0634} {\emph {\bibinfo {booktitle} {Proceedings of the 39th International Conference on Neural Information Processing Systems}}},\ \bibinfo {series and number} {NIPS '25}\ (\bibinfo  {publisher} {Curran Associates Inc.},\ \bibinfo {address} {Red Hook, NY, USA},\ \bibinfo {year} {2026})\BibitemShut {NoStop}%
\bibitem [{\citenamefont {Wang}\ \emph {et~al.}(2026)\citenamefont {Wang}, \citenamefont {Perkkola}, \citenamefont {Salmenperä}, \citenamefont {Meijer-van~de Griend},\ and\ \citenamefont {Nurminen}}]{WPSGNB26}%
  \BibitemOpen
  \bibfield  {author} {\bibinfo {author} {\bibfnamefont {C.-C.~J.}\ \bibnamefont {Wang}}, \bibinfo {author} {\bibfnamefont {F.}~\bibnamefont {Perkkola}}, \bibinfo {author} {\bibfnamefont {I.}~\bibnamefont {Salmenperä}}, \bibinfo {author} {\bibfnamefont {A.}~\bibnamefont {Meijer-van~de Griend}},\ and\ \bibinfo {author} {\bibfnamefont {J.~K.}\ \bibnamefont {Nurminen}},\ }\bibfield  {title} {\bibinfo {title} {Explainable quantum regression algorithm with encoded data structure},\ }\bibfield  {journal} {\bibinfo  {journal} {Quantum Machine Intelligence}\ }\textbf {\bibinfo {volume} {8}},\ \href {https://doi.org/10.1007/s42484-026-00453-x} {10.1007/s42484-026-00453-x} (\bibinfo {year} {2026})\BibitemShut {NoStop}%
\bibitem [{\citenamefont {Wiedmann}\ \emph {et~al.}(2025)\citenamefont {Wiedmann}, \citenamefont {Periyasamy},\ and\ \citenamefont {Scherer}}]{WPS25}%
  \BibitemOpen
  \bibfield  {author} {\bibinfo {author} {\bibfnamefont {M.}~\bibnamefont {Wiedmann}}, \bibinfo {author} {\bibfnamefont {M.}~\bibnamefont {Periyasamy}},\ and\ \bibinfo {author} {\bibfnamefont {D.~D.}\ \bibnamefont {Scherer}},\ }\bibfield  {title} {\bibinfo {title} {Fourier analysis of variational quantum circuits for supervised learning},\ }in\ \href {https://doi.org/10.1109/qce65121.2025.00196} {\emph {\bibinfo {booktitle} {2025 IEEE International Conference on Quantum Computing and Engineering (QCE)}}}\ (\bibinfo  {publisher} {IEEE},\ \bibinfo {year} {2025})\ p.\ \bibinfo {pages} {1785–1795}\BibitemShut {NoStop}%
\bibitem [{\citenamefont {Schuld}\ \emph {et~al.}(2021)\citenamefont {Schuld}, \citenamefont {Sweke},\ and\ \citenamefont {Meyer}}]{SSM21}%
  \BibitemOpen
  \bibfield  {author} {\bibinfo {author} {\bibfnamefont {M.}~\bibnamefont {Schuld}}, \bibinfo {author} {\bibfnamefont {R.}~\bibnamefont {Sweke}},\ and\ \bibinfo {author} {\bibfnamefont {J.~J.}\ \bibnamefont {Meyer}},\ }\bibfield  {title} {\bibinfo {title} {Effect of data encoding on the expressive power of variational quantum-machine-learning models},\ }\href {https://doi.org/10.1103/PhysRevA.103.032430} {\bibfield  {journal} {\bibinfo  {journal} {Phys. Rev. A}\ }\textbf {\bibinfo {volume} {103}},\ \bibinfo {pages} {032430} (\bibinfo {year} {2021})}\BibitemShut {NoStop}%
\bibitem [{\citenamefont {Li}\ \emph {et~al.}(2014)\citenamefont {Li}, \citenamefont {Bradley}, \citenamefont {Pawar},\ and\ \citenamefont {Ramchandran}}]{LBPR14}%
  \BibitemOpen
  \bibfield  {author} {\bibinfo {author} {\bibfnamefont {X.}~\bibnamefont {Li}}, \bibinfo {author} {\bibfnamefont {J.~K.}\ \bibnamefont {Bradley}}, \bibinfo {author} {\bibfnamefont {S.}~\bibnamefont {Pawar}},\ and\ \bibinfo {author} {\bibfnamefont {K.}~\bibnamefont {Ramchandran}},\ }\bibfield  {title} {\bibinfo {title} {The spright algorithm for robust sparse hadamard transforms},\ }in\ \href {https://doi.org/10.1109/ISIT.2014.6875155} {\emph {\bibinfo {booktitle} {2014 IEEE International Symposium on Information Theory}}}\ (\bibinfo {year} {2014})\ pp.\ \bibinfo {pages} {1857--1861}\BibitemShut {NoStop}%
\bibitem [{\citenamefont {Goldreich}(1998)}]{Gol98}%
  \BibitemOpen
  \bibfield  {author} {\bibinfo {author} {\bibfnamefont {O.}~\bibnamefont {Goldreich}},\ }\href@noop {} {\emph {\bibinfo {title} {Modern Cryptography, Probabilistic Proofs and Pseudorandomness}}}\ (\bibinfo  {publisher} {Springer-Verlag},\ \bibinfo {address} {Berlin, Heidelberg},\ \bibinfo {year} {1998})\BibitemShut {NoStop}%
\bibitem [{\citenamefont {Aghazadeh}\ \emph {et~al.}(2021)\citenamefont {Aghazadeh}, \citenamefont {Nisonoff}, \citenamefont {Ocal}, \citenamefont {Brookes}, \citenamefont {Huang}, \citenamefont {Koyluoglu}, \citenamefont {Listgarten},\ and\ \citenamefont {Rmchandran}}]{ANOBHKLR21}%
  \BibitemOpen
  \bibfield  {author} {\bibinfo {author} {\bibfnamefont {A.}~\bibnamefont {Aghazadeh}}, \bibinfo {author} {\bibfnamefont {H.}~\bibnamefont {Nisonoff}}, \bibinfo {author} {\bibfnamefont {O.}~\bibnamefont {Ocal}}, \bibinfo {author} {\bibfnamefont {D.}~\bibnamefont {Brookes}}, \bibinfo {author} {\bibfnamefont {Y.}~\bibnamefont {Huang}}, \bibinfo {author} {\bibfnamefont {O.}~\bibnamefont {Koyluoglu}}, \bibinfo {author} {\bibfnamefont {J.}~\bibnamefont {Listgarten}},\ and\ \bibinfo {author} {\bibfnamefont {K.}~\bibnamefont {Rmchandran}},\ }\bibfield  {title} {\bibinfo {title} {Epistatic net allows the sparse spectral regularization of deep neural networks for inferring fitness functions},\ }\href@noop {} {\bibfield  {journal} {\bibinfo  {journal} {Nat. Commun.}\ }\textbf {\bibinfo {volume} {12}} (\bibinfo {year} {2021})}\BibitemShut {NoStop}%
\bibitem [{\citenamefont {Johri}(2025)}]{joh25}%
  \BibitemOpen
  \bibfield  {author} {\bibinfo {author} {\bibfnamefont {S.}~\bibnamefont {Johri}},\ }\href {https://arxiv.org/abs/2501.02148} {\bibinfo {title} {Bit-bit encoding, optimizer-free training and sub-net initialization: techniques for scalable quantum machine learning}} (\bibinfo {year} {2025}),\ \Eprint {https://arxiv.org/abs/2501.02148} {arXiv:2501.02148 [quant-ph]} \BibitemShut {NoStop}%
\bibitem [{\citenamefont {Caro}\ \emph {et~al.}(2024)\citenamefont {Caro}, \citenamefont {Hinsche}, \citenamefont {Ioannou}, \citenamefont {Nietner},\ and\ \citenamefont {Sweke}}]{CHINS24}%
  \BibitemOpen
  \bibfield  {author} {\bibinfo {author} {\bibfnamefont {M.~C.}\ \bibnamefont {Caro}}, \bibinfo {author} {\bibfnamefont {M.}~\bibnamefont {Hinsche}}, \bibinfo {author} {\bibfnamefont {M.}~\bibnamefont {Ioannou}}, \bibinfo {author} {\bibfnamefont {A.}~\bibnamefont {Nietner}},\ and\ \bibinfo {author} {\bibfnamefont {R.}~\bibnamefont {Sweke}},\ }\bibfield  {title} {\bibinfo {title} {{Classical Verification of Quantum Learning}},\ }in\ \href {https://doi.org/10.4230/LIPIcs.ITCS.2024.24} {\emph {\bibinfo {booktitle} {15th Innovations in Theoretical Computer Science Conference (ITCS 2024)}}},\ \bibinfo {series} {Leibniz International Proceedings in Informatics (LIPIcs)}, Vol.\ \bibinfo {volume} {287},\ \bibinfo {editor} {edited by\ \bibinfo {editor} {\bibfnamefont {V.}~\bibnamefont {Guruswami}}}\ (\bibinfo  {publisher} {Schloss Dagstuhl -- Leibniz-Zentrum f{\"u}r Informatik},\ \bibinfo {address} {Dagstuhl, Germany},\ \bibinfo {year} {2024})\ pp.\ \bibinfo {pages} {24:1--24:23}\BibitemShut {NoStop}%
\bibitem [{\citenamefont {Knitter}\ \emph {et~al.}(2026)\citenamefont {Knitter}, \citenamefont {Mei}, \citenamefont {Kim}, \citenamefont {Chen}, \citenamefont {Yamada},\ and\ \citenamefont {Roetteler}}]{KMKCYR26}%
  \BibitemOpen
  \bibfield  {author} {\bibinfo {author} {\bibfnamefont {O.}~\bibnamefont {Knitter}}, \bibinfo {author} {\bibfnamefont {J.}~\bibnamefont {Mei}}, \bibinfo {author} {\bibfnamefont {S.~H.}\ \bibnamefont {Kim}}, \bibinfo {author} {\bibfnamefont {C.}~\bibnamefont {Chen}}, \bibinfo {author} {\bibfnamefont {M.}~\bibnamefont {Yamada}},\ and\ \bibinfo {author} {\bibfnamefont {M.}~\bibnamefont {Roetteler}},\ }\href {https://arxiv.org/abs/2610.00841} {\bibinfo {title} {Neural fourier surrogates for data reuploading quantum neural networks}} (\bibinfo {year} {2026}),\ \Eprint {https://arxiv.org/abs/2610.00841} {arXiv:2610.00841 [quant-ph]} \BibitemShut {NoStop}%
\bibitem [{\citenamefont {Belis}\ \emph {et~al.}(2026)\citenamefont {Belis}, \citenamefont {Bowles}, \citenamefont {Gupta}, \citenamefont {Peters},\ and\ \citenamefont {Schuld}}]{BBGPS26}%
  \BibitemOpen
  \bibfield  {author} {\bibinfo {author} {\bibfnamefont {V.}~\bibnamefont {Belis}}, \bibinfo {author} {\bibfnamefont {J.}~\bibnamefont {Bowles}}, \bibinfo {author} {\bibfnamefont {R.}~\bibnamefont {Gupta}}, \bibinfo {author} {\bibfnamefont {E.}~\bibnamefont {Peters}},\ and\ \bibinfo {author} {\bibfnamefont {M.}~\bibnamefont {Schuld}},\ }\href {https://arxiv.org/abs/2603.24654} {\bibinfo {title} {Spectral methods: crucial for machine learning, natural for quantum computers?}} (\bibinfo {year} {2026}),\ \Eprint {https://arxiv.org/abs/2603.24654} {arXiv:2603.24654 [quant-ph]} \BibitemShut {NoStop}%
\bibitem [{\citenamefont {Adcock}\ and\ \citenamefont {Cleve}(2002)}]{AR02}%
  \BibitemOpen
  \bibfield  {author} {\bibinfo {author} {\bibfnamefont {M.}~\bibnamefont {Adcock}}\ and\ \bibinfo {author} {\bibfnamefont {R.}~\bibnamefont {Cleve}},\ }\bibfield  {title} {\bibinfo {title} {A quantum goldreich-levin theorem with cryptographic applications},\ }in\ \href@noop {} {\emph {\bibinfo {booktitle} {STACS 2002}}}\ (\bibinfo  {publisher} {Springer Berlin Heidelberg},\ \bibinfo {address} {Berlin, Heidelberg},\ \bibinfo {year} {2002})\ pp.\ \bibinfo {pages} {323--334}\BibitemShut {NoStop}%
\bibitem [{\citenamefont {Bernstein}\ and\ \citenamefont {Vazirani}(1997)}]{BV97}%
  \BibitemOpen
  \bibfield  {author} {\bibinfo {author} {\bibfnamefont {E.}~\bibnamefont {Bernstein}}\ and\ \bibinfo {author} {\bibfnamefont {U.}~\bibnamefont {Vazirani}},\ }\bibfield  {title} {\bibinfo {title} {Quantum complexity theory},\ }\href {https://doi.org/10.1137/S0097539796300921} {\bibfield  {journal} {\bibinfo  {journal} {SIAM Journal on Computing}\ }\textbf {\bibinfo {volume} {26}},\ \bibinfo {pages} {1411} (\bibinfo {year} {1997})}\BibitemShut {NoStop}%
\bibitem [{\citenamefont {Fefferman}\ and\ \citenamefont {Umans}(2015)}]{FU15}%
  \BibitemOpen
  \bibfield  {author} {\bibinfo {author} {\bibfnamefont {B.}~\bibnamefont {Fefferman}}\ and\ \bibinfo {author} {\bibfnamefont {C.}~\bibnamefont {Umans}},\ }\href {https://arxiv.org/abs/1507.05592} {\bibinfo {title} {The power of quantum fourier sampling}} (\bibinfo {year} {2015}),\ \Eprint {https://arxiv.org/abs/1507.05592} {arXiv:1507.05592 [cs.CC]} \BibitemShut {NoStop}%
\bibitem [{\citenamefont {Bostanci}\ \emph {et~al.}(2025)\citenamefont {Bostanci}, \citenamefont {Haferkamp}, \citenamefont {Hangleiter},\ and\ \citenamefont {Poremba}}]{BHHP25}%
  \BibitemOpen
  \bibfield  {author} {\bibinfo {author} {\bibfnamefont {J.}~\bibnamefont {Bostanci}}, \bibinfo {author} {\bibfnamefont {J.}~\bibnamefont {Haferkamp}}, \bibinfo {author} {\bibfnamefont {D.}~\bibnamefont {Hangleiter}},\ and\ \bibinfo {author} {\bibfnamefont {A.}~\bibnamefont {Poremba}},\ }\bibfield  {title} {\bibinfo {title} {{Efficient Quantum Pseudorandomness from Hamiltonian Phase States}},\ }in\ \href {https://doi.org/10.4230/LIPIcs.TQC.2025.9} {\emph {\bibinfo {booktitle} {20th Conference on the Theory of Quantum Computation, Communication and Cryptography (TQC 2025)}}},\ \bibinfo {series} {Leibniz International Proceedings in Informatics (LIPIcs)}, Vol.\ \bibinfo {volume} {350},\ \bibinfo {editor} {edited by\ \bibinfo {editor} {\bibfnamefont {B.}~\bibnamefont {Fefferman}}}\ (\bibinfo  {publisher} {Schloss Dagstuhl -- Leibniz-Zentrum f{\"u}r Informatik},\ \bibinfo {address} {Dagstuhl, Germany},\ \bibinfo {year} {2025})\ pp.\ \bibinfo {pages} {9:1--9:18}\BibitemShut {NoStop}%
\bibitem [{\citenamefont {Vershynin}(2018)}]{Ver18}%
  \BibitemOpen
  \bibfield  {author} {\bibinfo {author} {\bibfnamefont {R.}~\bibnamefont {Vershynin}},\ }\href@noop {} {\emph {\bibinfo {title} {High-Dimensional Probability: An Introduction with Applications in Data Science}}},\ Cambridge Series in Statistical and Probabilistic Mathematics\ (\bibinfo  {publisher} {Cambridge University Press},\ \bibinfo {year} {2018})\BibitemShut {NoStop}%
\bibitem [{\citenamefont {Shor}(1994)}]{Sho94}%
  \BibitemOpen
  \bibfield  {author} {\bibinfo {author} {\bibfnamefont {P.}~\bibnamefont {Shor}},\ }\bibfield  {title} {\bibinfo {title} {Algorithms for quantum computation: discrete logarithms and factoring},\ }in\ \href {https://doi.org/10.1109/SFCS.1994.365700} {\emph {\bibinfo {booktitle} {Proceedings 35th Annual Symposium on Foundations of Computer Science}}}\ (\bibinfo {year} {1994})\ pp.\ \bibinfo {pages} {124--134}\BibitemShut {NoStop}%
\bibitem [{\citenamefont {Grover}(1996)}]{Gro96}%
  \BibitemOpen
  \bibfield  {author} {\bibinfo {author} {\bibfnamefont {L.~K.}\ \bibnamefont {Grover}},\ }\bibfield  {title} {\bibinfo {title} {A fast quantum mechanical algorithm for database search},\ }in\ \href {https://doi.org/10.1145/237814.237866} {\emph {\bibinfo {booktitle} {Proceedings of the Twenty-Eighth Annual ACM Symposium on Theory of Computing}}},\ \bibinfo {series and number} {STOC '96}\ (\bibinfo  {publisher} {Association for Computing Machinery},\ \bibinfo {address} {New York, NY, USA},\ \bibinfo {year} {1996})\ p.\ \bibinfo {pages} {212–219}\BibitemShut {NoStop}%
\bibitem [{\citenamefont {Lloyd}(1996)}]{Llo96}%
  \BibitemOpen
  \bibfield  {author} {\bibinfo {author} {\bibfnamefont {S.}~\bibnamefont {Lloyd}},\ }\bibfield  {title} {\bibinfo {title} {Universal quantum simulators},\ }\href {https://doi.org/10.1126/science.273.5278.1073} {\bibfield  {journal} {\bibinfo  {journal} {Science}\ }\textbf {\bibinfo {volume} {273}},\ \bibinfo {pages} {1073} (\bibinfo {year} {1996})}\BibitemShut {NoStop}%
\bibitem [{\citenamefont {Simon}(1994)}]{Sim94}%
  \BibitemOpen
  \bibfield  {author} {\bibinfo {author} {\bibfnamefont {D.}~\bibnamefont {Simon}},\ }\bibfield  {title} {\bibinfo {title} {On the power of quantum computation},\ }in\ \href {https://doi.org/10.1109/SFCS.1994.365701} {\emph {\bibinfo {booktitle} {Proceedings 35th Annual Symposium on Foundations of Computer Science}}}\ (\bibinfo {year} {1994})\ pp.\ \bibinfo {pages} {116--123}\BibitemShut {NoStop}%
\bibitem [{\citenamefont {Harrow}\ \emph {et~al.}(2009)\citenamefont {Harrow}, \citenamefont {Hassidim},\ and\ \citenamefont {Lloyd}}]{HHL09}%
  \BibitemOpen
  \bibfield  {author} {\bibinfo {author} {\bibfnamefont {A.~W.}\ \bibnamefont {Harrow}}, \bibinfo {author} {\bibfnamefont {A.}~\bibnamefont {Hassidim}},\ and\ \bibinfo {author} {\bibfnamefont {S.}~\bibnamefont {Lloyd}},\ }\bibfield  {title} {\bibinfo {title} {Quantum algorithm for linear systems of equations},\ }\href {https://doi.org/10.1103/PhysRevLett.103.150502} {\bibfield  {journal} {\bibinfo  {journal} {Phys. Rev. Lett.}\ }\textbf {\bibinfo {volume} {103}},\ \bibinfo {pages} {150502} (\bibinfo {year} {2009})}\BibitemShut {NoStop}%
\bibitem [{\citenamefont {Aaronson}\ and\ \citenamefont {Chen}(2017)}]{AC17}%
  \BibitemOpen
  \bibfield  {author} {\bibinfo {author} {\bibfnamefont {S.}~\bibnamefont {Aaronson}}\ and\ \bibinfo {author} {\bibfnamefont {L.}~\bibnamefont {Chen}},\ }\bibfield  {title} {\bibinfo {title} {Complexity-theoretic foundations of quantum supremacy experiments}\ }(\bibinfo {year} {2017})\ pp.\ \bibinfo {pages} {1--67}\BibitemShut {NoStop}%
\bibitem [{\citenamefont {Aaronson}\ and\ \citenamefont {Ambainis}(2018)}]{AA15}%
  \BibitemOpen
  \bibfield  {author} {\bibinfo {author} {\bibfnamefont {S.}~\bibnamefont {Aaronson}}\ and\ \bibinfo {author} {\bibfnamefont {A.}~\bibnamefont {Ambainis}},\ }\bibfield  {title} {\bibinfo {title} {Forrelation: A problem that optimally separates quantum from classical computing},\ }\href {https://doi.org/10.1137/15M1050902} {\bibfield  {journal} {\bibinfo  {journal} {SIAM Journal on Computing}\ }\textbf {\bibinfo {volume} {47}},\ \bibinfo {pages} {982} (\bibinfo {year} {2018})}\BibitemShut {NoStop}%
\bibitem [{\citenamefont {Bremner}\ \emph {et~al.}(2016)\citenamefont {Bremner}, \citenamefont {Montanaro},\ and\ \citenamefont {Shepherd}}]{BMS16}%
  \BibitemOpen
  \bibfield  {author} {\bibinfo {author} {\bibfnamefont {M.~J.}\ \bibnamefont {Bremner}}, \bibinfo {author} {\bibfnamefont {A.}~\bibnamefont {Montanaro}},\ and\ \bibinfo {author} {\bibfnamefont {D.~J.}\ \bibnamefont {Shepherd}},\ }\bibfield  {title} {\bibinfo {title} {Average-case complexity versus approximate simulation of commuting quantum computations},\ }\href {https://doi.org/10.1103/PhysRevLett.117.080501} {\bibfield  {journal} {\bibinfo  {journal} {Phys. Rev. Lett.}\ }\textbf {\bibinfo {volume} {117}},\ \bibinfo {pages} {080501} (\bibinfo {year} {2016})}\BibitemShut {NoStop}%
\bibitem [{\citenamefont {Leither}\ \emph {et~al.}(2026)\citenamefont {Leither}, \citenamefont {Kubal},\ and\ \citenamefont {Johri}}]{leither2026}%
  \BibitemOpen
  \bibfield  {author} {\bibinfo {author} {\bibfnamefont {S.}~\bibnamefont {Leither}}, \bibinfo {author} {\bibfnamefont {M.}~\bibnamefont {Kubal}},\ and\ \bibinfo {author} {\bibfnamefont {S.}~\bibnamefont {Johri}},\ }\href {https://arxiv.org/abs/2508.20992} {\bibinfo {title} {How many qubits does a machine learning problem require?}} (\bibinfo {year} {2026}),\ \Eprint {https://arxiv.org/abs/2508.20992} {arXiv:2508.20992 [quant-ph]} \BibitemShut {NoStop}%
\end{thebibliography}%

\appendix
\section{Complexity Theory}\label{complexity_theory}
The progress on quantum algorithms since the celebrated results of Shor, Grover, Lloyd, Harrow, Hassidim, Simon and others has been steady (see \cite{Sho94}, \cite{Gro96}, \cite{Llo96}, \cite{Sim94}, \cite{HHL09}). While these algorithms efficiently solve several specific problems, the general landscape of efficient quantum algorithms remains unclear. In the last decade sampling problems have become a promising avenue for analyzing this landscape and the development of practical algorithms (see \cite{AC17} and \cite{AA15}).

There are several theoretical results that support the utility of quantum Fourier sampling over classical methods. We begin with a precise statement of approximate Fourier sampling.
\begin{prob}[Approximate Fourier sampling, see section 7 of \cite{AA15}]
Fix an $\varepsilon >0$. The task is to produce a probabilistic algorithm, $\mathcal A$ with access to an oracle function $f \colon \mathbb Z_2^n \to \{-1,1\}$ such that each run of $\mathcal A$ samples a distribution, $\mu_{\mathcal A}$, on $\widehat{\mathbb Z_2}^n$ such that
$$\frac{1}{2} \sum_{\beta \in \hat{B}}\left\lvert \text{Pr}_{\mu_{\mathcal A}}(\beta) - |\hat{f}(\beta)|^2 \right\rvert < \varepsilon$$
where
$$\hat{f}(\beta) = \frac{1}{2^n} \sum_{b \in \mathbb Z_2^n} f(b)(-1)^{b\cdot \beta}.$$
\end{prob}
The quantum version of this problem provides access to the oracle unitary $U_f \ket{b} =f(b) \ket{b}$ and is trivially solved with $\varepsilon=0$ and a single call to the oracle by measuring the quantum circuit, $H^{\otimes n} U_f H^{\otimes n}\ket{0}^{\otimes n}$, called the quantum Fourier sampling algorithm.

The evidence cited here falls into two types of computational complexity problems, oracle query complexity and sampling complexity given access to a circuit. The classical query complexity of the approximate Fourier sampling problem is well known to be exponentially slower than the quantum counterpart. Namely, any probabilistic algorithm with access to the oracle $f$ must query the oracle $\Omega(2^n/n)$ times to meet a sufficiently small but fixed $\varepsilon$ error (see theorem 27 in \cite{AA15}). In contrast the quantum Fourier sampling algorithm makes a single query to the oracle. If \textit{one-way functions} exist, this result can be strengthened by restricting the space of oracles allowed proving a stronger query complexity lower bound in corollary 7.8 of \cite{AC17}.

While these are very nice results, they do not address the computational complexity of producing samples from a quantum circuit. Theorem 1 of \cite{BMS16} provides good evidence for the difficulty of sampling even a restricted class of quantum circuits called IQP (Instantaneous Quantum Polynomial time) circuits. These circuits have the form $\mathcal H^{\otimes n} \tilde{\mathcal C} \mathcal H^{\otimes n}$ where $\tilde{\mathcal C}$ is diagonal in the Pauli-$Z$ basis. They show that under a conjectural $\#P$-hardness of certain Ising partition functions, then the ability to classically sample IQP circuits in polynomial time implies the collapse of the polynomial hierarchy at the third level. A similar result also follows for the $\text{ngap}(f)$ problem where $f$ is restricted to degree three boolean polynomials.

These results highlight both the difficulty of proving any specific quantum algorithm is advantageous over any classical adversary and the strong potential of sampling problems.

\section{Ideal Quantum Fourier Sampling}\label{ideal_sampling}
We outline here the quantum Fourier sampling algorithm with a perfect oracle $U_*$. For more details on this circuit which also goes by the quantum Goldreich Levin algorithm see \cite{AR02}, \cite{BV97}, and \cite{FU15}. Let $U_*$ be a quantum oracle encoding a classical function, $C(z)\colon \{0,1\}^n \to \{0,1\}$
\begin{equation}
U_*\ket{0}\ket{z}=\ket{C(z)}\ket{z}
\end{equation}
and sample a circuit of the form
$$C = \begin{quantikz}[column sep=0.2cm]
\lstick{$\ket{0}$} & \qw & \gate[2]{U_*} & \gate{Z} & \gate[2]{U_*^{-1}} & \qw & \qw & \qw & \qw\\
\lstick{$\ket{0^n}$} & \gate{H^{\otimes n}}& \qw           & \qw      & \qw               & \qw & \gate{H^{\otimes n}} & \qw & |[meter]|
\end{quantikz}$$
to extract the magnitude of Fourier coefficients of $f(z) = (-1)^{C(z)}$. In this ideal situation we can decompose the circuit into the unitary V, defined as
\[
V\ket{z} = (-1)^{C(z)}\ket{z},
\]
which is realized by the following circuit after the top qubit is traced out:\\
$$\begin{quantikz}
\lstick{$\ket{0}$} & \gate[2]{U_*} & \gate{Z} & \gate[2]{U_*^{-1}} & \qw \\
\lstick{$\ket{z}$} & \qw           & \qw      & \qw               & \qw
\end{quantikz}$$
This can be seen as follows:
$$\ket{0}\ket{z}\xrightarrow{U_*}\ket{C(z)}\ket{z} \xrightarrow{Z\otimes I^{\otimes n}}(-1)^{C(z)}\ket{C(z)}\ket{z}$$
$$\xrightarrow{U_*^{-1}}(-1)^{C(z)}\ket{0}\ket{z}$$
Since \(V\) is diagonal in the computational basis, it can be expanded in the basis of tensor products of Pauli \(Z\) operators. We can then find the largest Pauli-$Z$ coefficient by Fourier sampling.

For each bit string \(s=(s_1,\dots,s_n)\in\{0,1\}^n\), define
$Z_s := \prod_{j=1}^n Z_j^{\,s_j}$ and write $V = \sum_{s\in\{0,1\}^n} a_s Z_s$.

Because
\[
Z_s\ket{z} = (-1)^{s\cdot z}\ket{z},
\]
where
\[
s\cdot z := \sum_{j=1}^n s_j z_j \pmod 2,
\]
we obtain by acting on \(\ket{z}\) that
\[
f(z) = \sum_{s\in\{0,1\}^n} a_s (-1)^{s\cdot z}.
\]
Thus the coefficients \(a_s\) are the Walsh--Hadamard coefficients of \(f\).
\[
a_s = 2^{-n}\sum_{z\in\{0,1\}^n} f(z)(-1)^{s\cdot z}.
\]

Now we prepare a state whose amplitudes are the coefficients \(a_s\). Start with the uniform superposition
\[
\ket{+}^{\otimes n}
=
\frac{1}{2^{n/2}}\sum_{z\in\{0,1\}^n}\ket{z}
=
H^{\otimes n}\ket{0^n}.
\]
Apply \(V\):
\[
V\ket{+}^{\otimes n}
=
\frac{1}{2^{n/2}}\sum_{z} f(z)\ket{z}.
\]
Now apply \(H^{\otimes n}\). 
\begin{align*}
H^{\otimes n}V\ket{+}^{\otimes n}
&=
\frac{1}{2^{n/2}}\sum_z f(z)\, H^{\otimes n}\ket{z} \\
&=
\frac{1}{2^{n/2}}\sum_z f(z)\left(
\frac{1}{2^{n/2}}\sum_s (-1)^{s\cdot z}\ket{s}
\right) \\
&=
\sum_s \left(
2^{-n}\sum_z f(z)(-1)^{s\cdot z}
\right)\ket{s} \\
&=
\sum_s a_s \ket{s}.
\end{align*}
Therefore the circuit
\[
\ket{0^n}
\;\xrightarrow{H^{\otimes n}}\;
\ket{+}^{\otimes n}
\;\xrightarrow{V}\;
\frac{1}{2^{n/2}}\sum_z f(z)\ket{z}
\;\xrightarrow{H^{\otimes n}}\;
\sum_s a_s \ket{s}
\]
produces a state whose computational-basis amplitudes are exactly the coefficients \(a_s\).

Measuring the final state in the computational basis yields an outcome \(\ket{0,s}\) with probability
\[
\Pr[s] = |a_s|^2.
\]

\section{Quantum Machine learning}\label{quantum_machine_learning}
We outline a typical preprocessing step and the subsequent loss function used in many machine learning and quantum machine learning algorithms including Red Cedar. We will see how this naturally leads to learning a probability distribution $F_*$.

For a set of data $Data \subset \mathbb R^m$ and a binary classifier $\text{Class} \colon Data \to \{0,1\}$, we first compress the data $Data$ into binary strings $\text{Bin} \colon Data \to \{0,1\}^n$ and define the classification function $C \colon \text{Bin}(Data) \to [0,1]$ by
$$C(b) = \frac{1}{|\{r \in Data|\text{Bin}(r)=b\}|} \sum_{\substack{r \in Data \\ \text{Bin}(r) = D}} \text{Class}(r).$$
Taking $F_*(b)$ to be the probability distribution on $\{0,1\}$ given by $\text{Pr}_{F_*}(0)=1-C(b)$ and $\text{Pr}_{F_*}(1)=C(b)$ then $\mathbb E[F_*(b)] = C(b)$.

This encoding scheme has nice properties such as being able to calculate how many qubits are required to encode a given dataset under a given classical preprocessing scheme \cite{leither2026}.

Red Cedar trains a unitary $U_*$ with batches of data by updating individual Pauli rotation gates. The unitary $U_*$ has a generic form
$$U_* \ket{0,b} = \alpha_{0,b} \ket{0,\varphi_{0,b}}+ \alpha_{1,b} \ket{1,\varphi_{1,b}}$$
where $b \in \{0,1\}^n$, $\varphi_{a,b} \in (\mathbb C^2)^{\otimes n}$ are unit vectors, and the loss function is a weighted sum of errors, $\mathcal E(b) =\left| |\alpha_{1,b}|^2 - \mathbb E[F_*(b)]\right|$, plus a penalty on the variance of the probabilities of measuring the correct class over the batch.

Now consider the loss function for simple boolean classification that measures the difference between the expected values $\mathbb E[F(b)]$ and a target expected values $\mathbb E[F_*(b)]$. In the binary classification case, $\mathbb E[F(b)] = |\alpha_{1,b}|^2$ and the loss function
$$\text{Loss}(b) = \mathbb V[F(b)]+\sum_{b \in Data} \left||\alpha_{1,b}|^2 - \mathbb E[F_*(b)]\right|$$
$$ = \mathbb V[F(b)]+ \frac{1}{2} \sum_{b \in Data} \lVert F(b) - F_*(b)\rVert_{\ell_1}$$
dominates an $\ell_1$ distance between $F$ and $F_*$. If the training data does not cover the entire feature input space, then this $\ell_1$ distance is not faithful. The degree to which such a loss function will pressure the algorithm to learn the target distribution $F_*$ will depend on the way the model generalizes off of the training data.

\end{document}